\documentclass[conference]{IEEEtran}
\usepackage{cite}
\usepackage{booktabs}
\usepackage{amsmath,amssymb,amsfonts}
\usepackage{amsthm}
\usepackage{algorithm}
\usepackage{algorithmicx}
\usepackage{algpseudocode}
\usepackage{graphicx}
\usepackage{url}

\newcommand{\method}{Proposed}
\newtheorem{proposition}{Proposition}

\begin{document}

\title{Economic Intent Assurance for Multi-Tenant AI-RAN:\\
A Bounded LLM Interface with Assurance-Gap Orchestration
}

\author{
\IEEEauthorblockN{Ziru Chen\textsuperscript{1},
Faquan Wang\textsuperscript{2},
Xing Hao\textsuperscript{3*}, and
Lin X. Cai\textsuperscript{1}}
\IEEEauthorblockA{\textsuperscript{1}Department of Electrical and Computer Engineering,
Illinois Institute of Technology, Chicago, IL, USA}
\IEEEauthorblockA{\textsuperscript{2}School of Engineering and Applied Science, Columbia University, New York, NY, USA}
\IEEEauthorblockA{\textsuperscript{3}School of Electronic Information,
Northwest University, Xi'an, China}
}

\maketitle

\begin{abstract}
Shared AI-RAN infrastructure can monetize residual accelerated compute, but an operator's business intent must be converted into enforceable tenant policies without giving a language model authority over radio protection or numerical control. We present an economic-intent assurance framework in which a large language model (LLM) extracts a bounded qualitative policy profile, a deterministic operator mapping produces tenant assurance targets, and an assurance-gap scheduler allocates only residual capacity after a hard RAN carve-out. On 80 held-out synthetic intents, free-form and schema-constrained extraction achieve 92.50\% and 91.25\% full-profile accuracy, respectively, versus 23.75\% for a frozen rule parser; schema constraints provide no observed accuracy improvement in this controlled test. Across 280 paired runtime simulations, raising the Bronze target from 0.2 to 0.8 increases Bronze fulfillment by 3.865 percentage points while reducing normalized revenue by 3.481\%. A 70-run no-gap ablation attributes up to 3.927 points of Bronze fulfillment gain and a 3.559\% revenue loss to the assurance factor, while its joint-attainment effect depends on operating condition. A price-dominance bound characterizes when the bounded multiplier cannot reverse the nominal class ordering. All allocations preserve the RAN carve-out by design. The results expose a measurable revenue--assurance tradeoff rather than a service-level objective (SLO) guarantee.
\end{abstract}

\begin{IEEEkeywords}
AI-RAN, agentic AI, intent-based networking, resource orchestration, multi-tenancy, assurance, techno-economics.
\end{IEEEkeywords}

\section{Introduction}

AI-RAN integrates radio-access-network (RAN) processing and artificial-intelligence workloads on shared accelerated infrastructure \cite{AIRANAlliance2024Vision}, extending cloud-RAN baseband pooling \cite{chen2017optimal}. Beyond pooling, it creates an economic opportunity: capacity left after time-critical RAN processing can serve revenue-generating AI requests. Realizing that opportunity is not only a utilization problem. The operator must decide how residual capacity should be divided among tenants with different prices and service expectations while ensuring that AI execution never compromises the protected RAN workload.

This decision is difficult because business intent and runtime control operate at different levels. An operator may ask to protect premium services, preserve basic access during congestion, or balance tenant assurance against revenue. Such statements do not specify per-slot allocations, numerical assurance targets, or which deadline-constrained request should run next. Moreover, a policy can be syntactically valid but unattainable under the realized residual capacity and offered load. Since revenue is earned only when a request completes before its deadline, reallocating service toward a stressed lower-price tenant can improve its fulfillment while reducing total realized value. A useful control interface must therefore separate interpretation, policy validation, protected execution, and empirical assurance measurement.

Existing orchestration work addresses parts of this problem. Protected shared-compute and deadline-aware methods coordinate elastic AI workloads with RAN functions, placement, and utilization \cite{Shah2025CAORA,li2026deadline}, as does context-aware edge orchestration \cite{guan2024context}. O-RAN further provides open interfaces and RAN Intelligent Controller (RIC) roles for programmable control \cite{Polese2023UnderstandingORAN}. These approaches establish feasible resource sharing and online coordination, but do not define how a qualitative economic objective should become a bounded tenant-assurance policy or how its cost should be measured through request completions.

Intent-based networking provides the complementary management abstraction by separating declarative outcomes from their implementation \cite{clemm2022intent}; 3GPP also specifies intent-driven management services for mobile networks \cite{3GPP2026TS28312}. Recent LLM-assisted and agentic RAN systems translate natural language into objectives, constraints, configurations, or deployable policies \cite{Bimo2025IntentLLM,Shokouhi2026AgenticORAN}, and intent-aware scheduling studies priority and violation behavior \cite{Nahum2025IntentScheduler}. However, allowing a probabilistic interpreter to invent numerical targets or directly manipulate protected resources would create an unsafe and difficult-to-replay control boundary. The relevant question is therefore not whether an LLM can generate a policy, but which semantic decisions it may make and which numerical decisions must remain deterministic.

Economic studies expose another part of the gap. AI-RAN techno-economic models quantify revenue opportunities from residual accelerated compute \cite{gemmi2026techno}; adjacent multi-access edge computing (MEC) work combines pricing or budgeted cost optimization with quality of service (QoS) and service-level agreement (SLA) constraints \cite{Fan2024MECSlicing,chen2025cost}. Multi-tenant inference scheduling likewise considers SLA urgency and fairness \cite{Lin2026CoLoRA}. Nevertheless, aggregate revenue or cost decisions do not reveal whether deadline-level execution actually satisfies multiple tenant targets in the same assurance window. Taken together, the literature leaves a missing link between bounded economic-language interpretation, deterministic tenant targets, hard RAN protection, and request-level evidence of the resulting revenue--assurance tradeoff.

\begin{figure*}[t]
    \centering
    \includegraphics[width=0.95\textwidth]{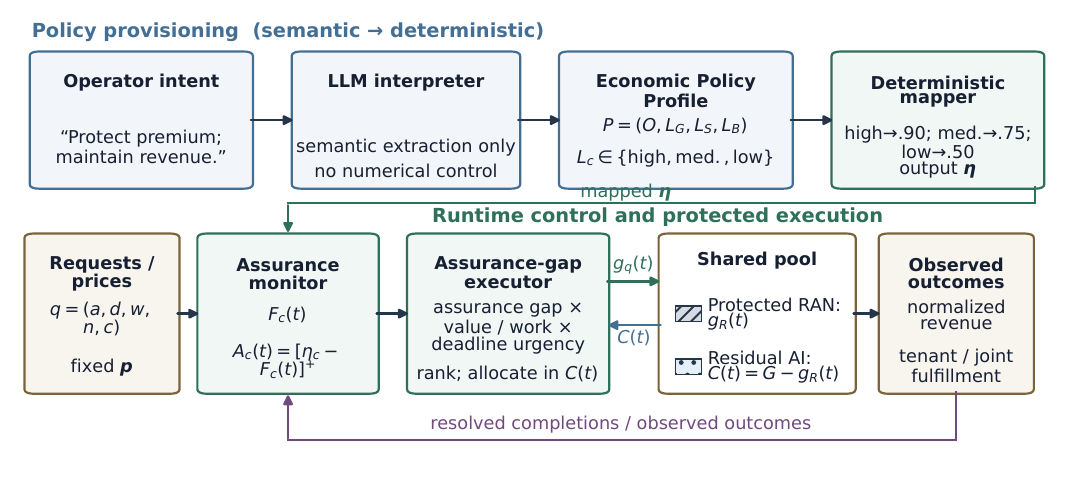}
    \caption{Economic-intent assurance framework for protected shared AI-RAN execution. The LLM performs semantic extraction only. A deterministic mapper produces $\boldsymbol{\eta}$, while the runtime monitor and executor allocate only residual capacity $C(t)$ after the RAN carve-out. Revenue and fulfillment are observed outcomes, not guarantees.}
    \label{fig:framework}
\end{figure*}

We address this gap through the pipeline in Fig.~\ref{fig:framework}. A language model performs semantic extraction only, returning a bounded qualitative economic profile. It cannot choose prices, invent numerical targets, allocate capacity, or modify the RAN carve-out. An operator-defined mapper and validator produce a numerical assurance vector, after which a lightweight online executor ranks active AI requests using economic value, deadline urgency, and the observed gap between fulfillment and target. Because execution is restricted to residual capacity, semantic errors cannot bypass RAN protection. Because outcomes are measured over deadline-resolved requests, the framework exposes both the economic cost and the attainable scope of tenant protection rather than treating intent satisfaction as automatic.

The contributions are threefold:
\begin{itemize}
    \item We define a bounded economic policy profile and a deterministic intent-to-assurance boundary that separates probabilistic semantic extraction from prices, numerical targets, feasibility, and protected AI-RAN control.
    \item We formulate completion-based realized revenue under RAN protection, deadlines, and multi-tenant assurance windows; introduce an assurance-gap executor with per-slot complexity $O(N_t\log N_t)$ for three tenants; and derive a bound that relates class prices to the maximum effect of assurance pressure.
    \item We evaluate 80 held-out intents, four runtime schedulers across 280 paired simulations, policy and load response, and a 70-run no-gap ablation. The results identify target-responsive tenant redistribution and a measurable revenue--assurance tradeoff without claiming universal dominance or guaranteed SLO fulfillment.
\end{itemize}

\section{System Model and Intent Interface}

\subsection{Protected Shared Compute and Requests}

Consider one normalized shared accelerator pool of capacity $G=1$. RAN demand is protected first and represented by
\begin{equation}
g_R(t)=\operatorname{clip}\!\left(0.5+0.2\sin\frac{2\pi t}{T_R},0.3,0.7\right),
\end{equation}
leaving residual AI capacity $C(t)=G-g_R(t)$. The periodic profile is a stylized design model, not a measured trace. Every scheduler satisfies $\sum_q g_q(t)\leq C(t)$ by construction.

An AI request is $q=(a_q,d_q,w_q,n_q,c_q)$, where $a_q$ and $d_q$ are its arrival and deadline, $w_q$ is normalized work, $n_q$ is token demand, and $c_q\in\{G,S,B\}$ is its tenant class. Its normalized value is $v_q=p_{c_q}n_q$. Let $x_q=1$ only if the request completes by $d_q$. Feasible service satisfies
\begin{equation}
\sum_{t=a_q}^{d_q-1}g_q(t)\geq w_qx_q, \qquad
\sum_q g_q(t)\leq C(t).
\end{equation}
The ideal offline objective $\max\sum_q v_qx_q$ is a framing device; the online method below neither solves it optimally nor guarantees stochastic SLOs.

\subsection{Bounded Economic Policy Profile}

The interpreter extracts
\begin{equation}
P=(O,L_G,L_S,L_B),
\end{equation}
where $O$ is one of four bounded economic objectives and $L_c\in\{\texttt{high},\texttt{medium},\texttt{low}\}$. An operator-defined mapping assigns $\texttt{high}\mapsto0.90$, $\texttt{medium}\mapsto0.75$, and $\texttt{low}\mapsto0.50$. These are representative design points, not industry-standard contracts. The objective label supports interpretation and conflict checking but does not select the runtime controller. Schema, range, conflict, and immutable RAN-boundary checks precede execution.

For assurance window $W_k=[kH,(k+1)H)$, let $\mathcal Q_{c,k}$ contain class-$c$ requests whose deadlines fall in $W_k$. The resolved-request fulfillment and target are
\begin{equation}
F_{c,k}=\frac{\sum_{q\in\mathcal Q_{c,k}}x_q}{|\mathcal Q_{c,k}|},
\qquad F_{c,k}\geq\eta_c.
\end{equation}
Empty class windows are excluded. Joint policy satisfaction requires all three nonempty class targets to hold in the same complete window.

The interface distinguishes three validity layers. \emph{Semantic validity} asks whether the extracted objective and qualitative levels match the operator's statement. \emph{Policy validity} checks schema membership, ranges, conflicts, and the immutable RAN boundary before a profile is admitted. \emph{Runtime attainability} asks whether the mapped targets can actually be met under the realized capacity and workload. Passing the first two layers therefore authorizes execution but does not certify the third. Invalid profiles are rejected rather than repaired by the runtime, and operator-defined prices and numerical mappings remain outside the LLM's authority.

\section{Assurance-Gap Revenue Executor}

Within the active window, the monitor computes class fulfillment $F_c(t)$ from deadline-resolved requests and uses neutral initialization before the first resolution. The assurance gap is
\begin{equation}
A_c(t)=[\eta_c-F_c(t)]^+.
\end{equation}
Each active request receives score
\begin{equation}
S_q(t)=\left(1+A_{c_q}(t)\right)
\frac{p_{c_q}n_q}{w_q(d_q-t+\epsilon)}, \quad \epsilon=10^{-9}.
\label{eq:score}
\end{equation}
The executor sorts requests by decreasing $S_q(t)$, uses request ID as the final tie-break, and greedily allocates residual capacity up to remaining work. The three factors in \eqref{eq:score} represent assurance pressure, economic value per work, and deadline urgency. With $N_t$ active requests and $C$ tenants, the implemented per-slot time is $O(C+N_t\log N_t)$ and working space is $O(C+N_t)$; for fixed $C=3$, sorting dominates.

To isolate the assurance factor, the frozen ablation removes only $1+A_{c_q}(t)$:
\begin{equation}
S_q^{\mathrm{no\ gap}}(t)=
\frac{p_{c_q}n_q}{w_q(d_q-t+\epsilon)}.
\label{eq:nogap}
\end{equation}

Algorithm~\ref{alg:executor} summarizes the online procedure. Deadline-resolved requests update the monitor before new scores are computed, so the controller never credits unfinished work as fulfillment. Neutral initialization avoids an artificial deficit before a class has any resolved request. The final request-ID tie-break makes replay deterministic on a fixed trace.

\begin{algorithm}[t]
\caption{Assurance-Gap Runtime Execution}
\label{alg:executor}
\begin{algorithmic}[1]
\Require Residual capacity $C(t)$, targets $\boldsymbol{\eta}$, active requests
\For{each slot $t$}
    \State Resolve expired deadlines and update $F_c(t)$
    \State Set $A_c(t)\leftarrow[\eta_c-F_c(t)]^+$ for each class $c$
    \State Compute $S_q(t)$ from \eqref{eq:score} for every active $q$
    \State Sort by decreasing score, then increasing request ID
    \State Greedily allocate at most $C(t)$ up to remaining work
    \State Record completions; carry unfinished eligible requests forward
\EndFor
\end{algorithmic}
\end{algorithm}

Two invariants follow directly from this separation. First, every allocation is drawn from $C(t)$ after $g_R(t)$ is reserved, so the executor cannot violate the RAN carve-out. Second, $1+A_c(t)$ changes ordering but never creates capacity. Because $F_c(t)\in[0,1]$, the factor is monotone in the observed deficit and bounded by $1+\eta_c$; it is therefore a priority multiplier rather than an admission or feasibility mechanism.

\begin{proposition}[Price dominance under the normalized workload]
\label{prop:price}
Under $w_q=n_q/2000$, requests with equal remaining slack are ranked by $(1+A_c)p_c$. A class-$c$ request can outrank a class-$c'$ request only if $(1+\eta_c)p_c>p_{c'}$. With $(p_G,p_S,p_B)=(3,2,1)$ and $\eta_B\leq0.8$, Bronze cannot outrank Silver or Gold at equal slack.
\end{proposition}

The bound does not establish global target infeasibility: heterogeneous slack can still change request order. It instead identifies a structural limit of the tested price--assurance mapping and motivates the policy-response experiment below.

\section{Evaluation}

\subsection{Protocol}

Table~\ref{tab:setup} summarizes the normalized simulator. Poisson arrival rates are derived from offered load $\rho=\lambda\mathbb E[w_q]/\mathbb E[C(t)]$. Each request has four eligible service slots $[a_q,d_q)$, and $w_q=n_q/2000$. We compare work-conserving Equal Share, earliest-deadline-first (EDF), Revenue Greedy, and \method. Ten paired seeds share immutable traces. Reported intervals are two-sided 95\% percentile-bootstrap confidence intervals over seeds (10,000 resamples); they are not significance tests.

\begin{table}[t]
\caption{Normalized Runtime Configuration}
\label{tab:setup}
\centering
\footnotesize
\begin{tabular}{@{}ll@{}}
\toprule
Parameter & Value \\
\midrule
Horizon / assurance window & $10{,}000$ / $100$ slots \\
Load $\rho$ & $0.75,1.0,1.25$ \\
Tenant mix $(G,S,B)$ & $(0.2,0.3,0.5)$ \\
Price ratio $(p_G,p_S,p_B)$ & $(3,2,1)$ \\
Nominal targets $(\eta_G,\eta_S,\eta_B)$ & $(0.90,0.75,0.50)$ \\
Bronze target sweep & $0.2,0.4,0.6,0.8$ \\
Tokens (probability) & $512/1024/2048$ $(0.3/0.5/0.2)$ \\
Deadline / seeds & $4$ slots / $10$ \\
\bottomrule
\end{tabular}
\end{table}

Fulfillment is the fraction of deadline-resolved requests completed on time. Realized normalized revenue counts $p_cn_q$ once for each on-time completion and is not a monetary quantity. Complete windows 1--99 are used for joint satisfaction; the left- and right-truncated boundary windows are excluded. Across 280 formal runs, every method records zero RAN-protection violations.

The experiment runner stores slot, allocation, request, window, and run-summary artifacts. Paired comparisons reuse immutable arrival and capacity traces rather than merely sharing a random seed. The formal study contains 27,720 complete assurance windows across 280 scheduler runs, and all are eligible for the joint metric. The 70 ablation runs additionally verify workload hashes against their corresponding accepted traces, isolating the score change from workload variation.

For each condition and seed, the trace fixes request arrival, class, token size, work, deadline, and the residual-capacity sequence before any scheduler is invoked. All methods consequently see the same feasible service opportunities in the same order. Pairing is retained when bootstrapping method differences: a resample draws seed indices and applies them to both members of the comparison. This removes between-trace variation from the reported contrast, although ten seeds still limit precision for rare window-level events.

\subsection{Bounded Intent Interpretation}

We curate 100 synthetic English intents with fixed semantic-source separation: 20 calibration and 80 test records across revenue, premium protection, balanced service, basic protection, congestion, and conflict categories. The test set contains 42 paraphrase groups used as resampling clusters. We requested \texttt{gpt-5.6-terra} through the Codex subscription interface; the interface exposed neither a verifiable model snapshot nor temperature control. Prompts were developed only on the calibration split, and the qualitative labels, prompts, and deterministic mapping were frozen before test execution. Primary intervals use 2,000 cluster resamples.

\begin{table}[t]
\caption{Intent Results on 80 Held-Out Synthetic Records}
\label{tab:intent}
\centering
\footnotesize
\setlength{\tabcolsep}{3.2pt}
\begin{tabular}{@{}lccccc@{}}
\toprule
Method & Obj. & Level & Profile & SLO MAE & Conf. F1 \\
\midrule
Rule parser & .750 & .558 & .238 & .0979 & .286 \\
Free-form v3 & \textbf{.963} & .983 & \textbf{.925} & \textbf{.0056} & \textbf{.923} \\
Structured v3 & .950 & \textbf{.983} & .913 & \textbf{.0056} & \textbf{.923} \\
\bottomrule
\end{tabular}
\end{table}

Table~\ref{tab:intent} shows that both LLM conditions outperform the frozen rule parser on this bounded test set. Free-form minus rule full-profile accuracy is $+0.6875$ with cluster CI $[0.5921,0.7821]$; structured minus rule is $+0.6750$ $[0.5823,0.7733]$. The rule parser is a deterministic front-end baseline, not a competitive semantic model; this comparison tests whether a frozen keyword grammar covers the interface's paraphrase space. All methods produce contract-valid first-pass outputs. Structured output provides no observed accuracy improvement over free form: its paired full-profile difference is $-0.0125$ $[-0.0534,0.0256]$. Mapped-SLO MAE is computed from qualitative-profile errors; the LLM does not invent numeric SLOs.

Conflict detection follows the same pattern: free-form and structured extraction each obtain conflict F1 $0.9231$, versus $0.2857$ for the rule parser. On the six gold conflict records, conflict-type accuracy is $1.0$ for both LLM conditions and $0.1667$ for the rule parser. These six cases are useful boundary checks but too few to support a broad rare-conflict claim; the main semantic conclusion rests on the complete frozen test set and grouped resampling.

\begin{figure*}[t]
    \centering
    \includegraphics[width=0.90\textwidth]{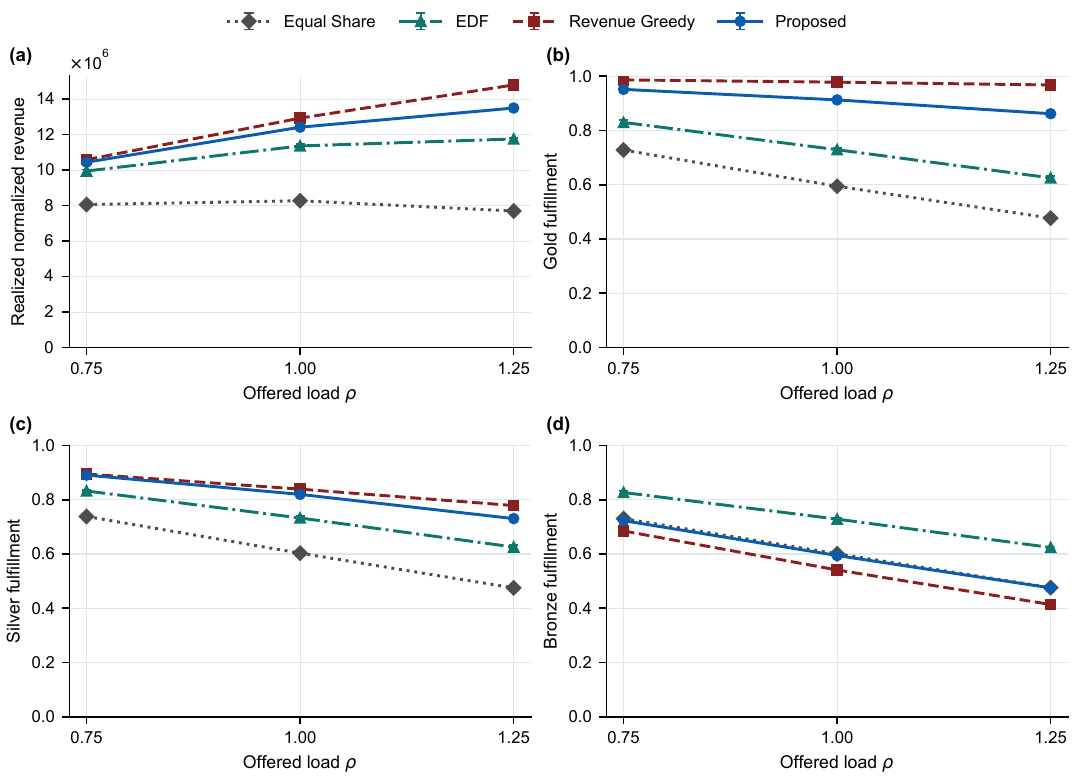}
    \caption{Load response in the normalized AI-RAN scenario. (a) Realized normalized revenue and (b)--(d) tenant fulfillment for four schedulers over $\rho\in\{0.75,1.0,1.25\}$. Points are means across 10 paired seeds; error bars are 95\% seed-bootstrap CIs. No method leads all metrics.}
    \label{fig:load}
\end{figure*}

\subsection{Load and Policy Response}

Figure~\ref{fig:load} shows that Revenue Greedy earns the highest revenue, whereas \method{} trades revenue for a different tenant allocation. For \method, complete-window joint satisfaction falls from 0.7919 at $\rho=0.75$ to 0.1616 at $\rho=1.25$. Relative to Revenue Greedy, its joint-rate difference changes from $-0.0970$ $[-0.1152,-0.0788]$ at low load to $+0.0313$ $[0.0172,0.0455]$ at high load. Thus, assurance-aware behavior becomes useful only conditionally under contention; it does not establish revenue or baseline dominance.

The broader baseline pattern reinforces this interpretation. \method{} exceeds Equal Share in joint satisfaction under every tested load and policy condition, but its advantage over EDF is not uniform: at $\eta_B=0.8$, the paired difference is $-0.0030$ with CI $[-0.0182,0.0131]$. Revenue Greedy remains the revenue leader because its ranking directly favors price-weighted completed work. Accordingly, no single scheduler dominates the revenue, per-class fulfillment, and joint-attainment axes.

\begin{figure*}[t]
    \centering
    \includegraphics[width=0.90\textwidth]{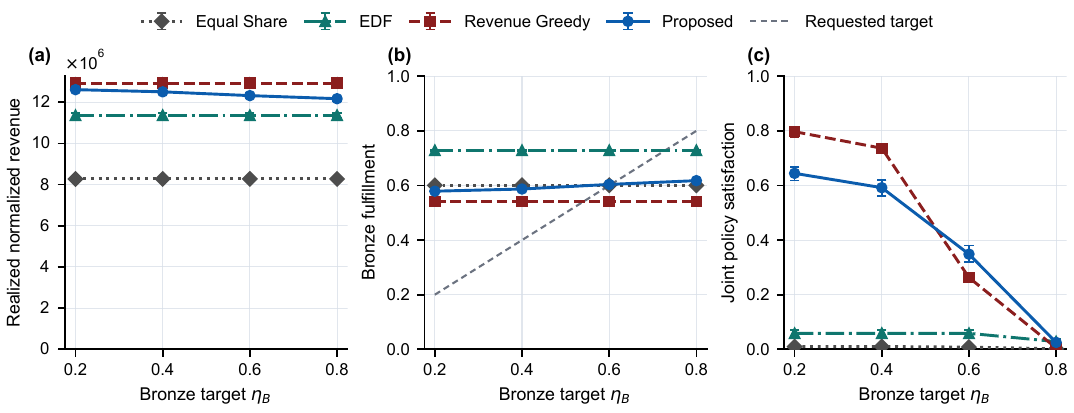}
    \caption{Bronze-policy response at $\rho=1$. (a) Realized normalized revenue, (b) Bronze fulfillment, and (c) complete-window joint policy satisfaction as $\eta_B$ varies. Means and 95\% seed-bootstrap CIs use 10 paired seeds. The gray line in (b) is the requested target, not an achieved or oracle result.}
    \label{fig:policy}
\end{figure*}

Figure~\ref{fig:policy} isolates contract strictness at $\rho=1$. Raising $\eta_B$ from 0.2 to 0.8 increases Bronze fulfillment from 0.5790 to 0.6177 but reduces normalized revenue from $12.609$ to $12.170$ million, a 3.481\% decrease. Joint satisfaction simultaneously falls from 0.6444 to 0.0253 because the requested target tightens faster than achieved service. Target responsiveness therefore differs from target attainability.

This sweep provides the paper's central tradeoff. Across the endpoint change, 3.865 additional percentage points of Bronze requests finish on time, but the value-weighted completion total falls by approximately $0.439$ million normalized units. The loss is not a fee paid to satisfy a guaranteed contract: the strictest target remains above the achieved Bronze fraction. Rather, the policy changes the distribution of scarce completions toward a lower-price class. Reporting only revenue would hide this redistribution, while reporting only Bronze fulfillment would hide its economic cost; the two axes and the joint-window rate are needed together.

\subsection{Assurance-Gap Ablation}

The 70-run ablation reuses accepted workload hashes and changes only \eqref{eq:score} to \eqref{eq:nogap}. Table~\ref{tab:ablation} reports \method{} minus no-gap differences. In the target sweep, the gap factor increasingly reallocates completions toward Bronze while reducing revenue. At $\eta_B=0.8$, Bronze fulfillment increases by 3.927 percentage points $[3.744,4.104]$, revenue decreases by 3.559\%, and joint satisfaction increases by 1.212 points $[0.404,2.222]$. The joint effect is negative at $\eta_B=0.4$ and indistinguishable from zero at $0.2$, so the mechanism provides target-responsive redistribution rather than a uniform joint-attainment gain.

\begin{table}[t]
\caption{Proposed Minus No-Gap, Target and Load Sweeps}
\label{tab:ablation}
\centering
\footnotesize
\setlength{\tabcolsep}{4.1pt}
\begin{tabular}{@{}lccc@{}}
\toprule
Condition & $\Delta$Revenue (\%) & $\Delta F_B$ (pp) & $\Delta$Joint (pp) \\
\midrule
\multicolumn{4}{@{}l}{\emph{Bronze target sweep} ($\rho=1$)}\\
$\eta_B=0.2$ & $-0.08$ & $+0.06$ & $+0.10$ \\
$\eta_B=0.4$ & $-0.92$ & $+0.86$ & $-2.83$ \\
$\eta_B=0.6$ & $-2.38$ & $+2.54$ & $+3.43$ \\
$\eta_B=0.8$ & $-3.56$ & $+3.93$ & $+1.21$ \\
\addlinespace
\multicolumn{4}{@{}l}{\emph{Load sweep} (nominal $\boldsymbol{\eta}$)}\\
$\rho=0.75$ & $-0.52$ & $+0.46$ & $-1.41$ \\
$\rho=1.00$ & $-1.61$ & $+1.59$ & $-0.61$ \\
$\rho=1.25$ & $-3.88$ & $+2.47$ & $+0.91$ \\
\bottomrule
\end{tabular}
\end{table}

The load sweep shows the same redistribution: the assurance factor raises Bronze fulfillment and lowers revenue, while its joint effect changes sign with contention. The paired joint-satisfaction intervals are $[-2.222,-0.606]$, $[-2.525,1.212]$, and $[-0.202,2.121]$ points at $\rho=0.75$, $1.0$, and $1.25$; only the low-load decrease excludes zero. Because joint satisfaction is an intersection of three class events, improving the stressed class need not improve the joint metric.

\section{Limitations and Discussion}

The intent corpus is synthetic, author-curated, English-only, and evaluated against a finite rubric. It tests a controlled interface rather than open-domain operator language, multilingual robustness, or resistance to adversarial instructions. The runtime study is likewise a stylized simulator with Poisson arrivals, one periodic capacity trace, three tenant labels, fixed four-slot deadlines, normalized prices, and ten seeds. No operator trace, hardware latency, energy, or deployment result is claimed.

The validator establishes policy admissibility, not feasibility. We do not compute an offline oracle or a workload-dependent upper bound before accepting a target vector, and the online heuristic cannot guarantee any stochastic SLO. Joint satisfaction is an empirical complete-window diagnostic; it should not be read as a contractual availability guarantee. A deployment would require admission control, uncertainty-aware feasibility estimates, and an operator-defined response when targets are predicted to be unattainable.

Proposition~\ref{prop:price} bounds the tested mechanism only at equal slack: the bounded multiplier cannot reverse the nominal class price order in that case, but deadline differences can still change request ranking. This structural limit helps explain the moderate redistribution observed here without proving that a target is globally infeasible. Future work should evaluate measured workloads, heterogeneous value density, alternative price/target mappings, feasibility or oracle bounds, and adaptive assurance pressure that leaves protected numerical control deterministic.

\section{Conclusion}

We presented a bounded economic-intent assurance framework that separates LLM semantic interpretation from deterministic policy mapping and protected runtime control. In the controlled intent study, schema-constrained output shows no observed accuracy improvement over free form. Paired runtime and no-gap experiments show that assurance pressure reallocates service toward the stressed tenant at a measurable revenue cost, with condition-dependent joint-attainment effects. The price-dominance bound identifies a structural limit of the tested mapping. The framework therefore makes the cost and attainable scope of economic intent observable without claiming optimal revenue or guaranteed SLO fulfillment.

\bibliographystyle{IEEEtran}
\bibliography{references}

\end{document}